\documentclass[journal]{IEEEtran}

\usepackage{cite}
\usepackage{amsmath,amssymb,amsthm}
\usepackage{booktabs}
\usepackage{algorithm}
\usepackage{algpseudocode}
\newtheorem{theorem}{Theorem}

\newtheorem{proposition}[theorem]{Proposition}
\newtheorem{corollary}[theorem]{Corollary}
\newtheorem{remark}[theorem]{Remark}

\newcommand{\F}{\mathbb{F}}
\newcommand{\Z}{\mathbb{Z}}
\newcommand{\supp}{\mathrm{supp}}
\newcommand{\wt}{\mathrm{wt}}
\newcommand{\rs}{\mathrm{rs}}

\newcommand{\cQ}{\mathcal{Q}}

\begin{document}
\title{Quantum Locally Repairable Codes from Bicycle Codes}

\author{Ruipan~Yang,
        Qiang~Fu,
        and~Liangdong~Lu
\thanks{R. Yang is with the Fundamentals Department, Air Force Engineering
University, 1st Changledong Street, Xi'an, 710000, Shaanxi, China
(e-mail: yangruipan@aliyun.com).}
\thanks{Q. Fu is with the Fundamentals Department, Air Force Engineering
University, 1st Changledong Street, Xi'an, 710000, Shaanxi, China
(e-mail: qiang\_fu@aliyun.com).}
\thanks{L. Lu is with the Fundamentals Department, Air Force Engineering
University, 1st Changledong Street, Xi'an, 710000, Shaanxi, China
(e-mail: kelinglv@163.com).}
\thanks{Manuscript created September 10, 2026.}}

\markboth{}%
{Yang \MakeLowercase{\textit{et al.}}: Quantum Locally Repairable Codes from Bicycle Codes}

\maketitle

\begin{abstract}
In this paper, we study quantum locally repairable codes (qLRCs), in which any single erased qudit can be recovered from only a few others. qLRCs are a candidate primitive for large-scale quantum data storage. Known qLRC constructions are algebraic (evaluation codes, cyclic or constacyclic codes, algebraic-geometry codes, matrix-product codes, combinatorial designs); none exploits the quantum LDPC families used in fault-tolerant practice. We show that strict bicycle codes, i.e., the self-orthogonal CSS codes with $H_X=H_Z=[A\mid A^T]$ and $A$ a circulant of column weight $w$, are binary quantum LDPC codes that are qLRCs with locality $r\le2w-1$. We determine their recovery-set structure ($t=w$ sets per qudit, pairwise intersections even and at least $2$, with a difference-set formula for the intersection parameter), the dimension $k=2\deg\gcd(a,\bar a,x^\ell-1)$, and two-sided distance bounds. A Magma-assisted search certifies 41 new binary qLRCs, all with locality $r\le7$, including an $[\![80,10,8]\!]$ code with $kd^2/n=8.0$. Compared with the bivariate bicycle benchmark $[\![72,12,6]\!]$ (locality $9$, failing the punctured-code criterion), our $[\![72,12,6]\!]$ has locality $7$. Bicycle qLRCs thus fill a previously open niche: genuinely LDPC quantum LRCs with certified locality and an explicit availability structure.
\end{abstract}

\begin{IEEEkeywords}
Quantum error correction, quantum locally repairable codes, bicycle codes, quantum LDPC codes, CSS codes, availability.
\end{IEEEkeywords}

\IEEEpeerreviewmaketitle

\section{Introduction}
\IEEEPARstart{L}{ocally} repairable codes (LRCs) are among the most useful coding-theoretic tools for classical distributed data storage, since they permit efficient recovery from localized failures as well as global recovery from larger errors~\cite{GG23}. Quantum locally repairable codes (qLRCs), introduced by Golowich and Guruswami~\cite{GG23}, bring this primitive to quantum data storage: any single erased qudit of a code state can be restored by a quantum channel that accesses only a small set of other qudits. As shown in~\cite{GG23}, Singleton-like bounds for qLRCs imply bounds for quantum LDPC codes, so qLRCs are a useful angle on locality in quantum coding theory.

Known qLRC constructions all come from algebraic coding theory: quantum Tamo--Barg-type evaluation codes and their folded versions~\cite{GG23,SRT24,GKT26}, optimal pure constructions from classical optimal LRCs via CSS~\cite{LCEL25}, matrix-product codes~\cite{GHMR23,CZ25,ZC25}, the Hermitian construction with $t$-designs or with classical QECC families~\cite{LLLLL25,LLLL25b}, constacyclic, repeated-root and other cyclic codes~\cite{YFL26,RRB26}, subset-inclusion designs with intersecting recovery sets~\cite{SRBB26}, graph-product constructions with intersecting recovery sets~\cite{BGL25}, and entanglement-assisted versions~\cite{LLLLZ26,KB26b,KMS26,GHMM26b}. None of these families is a quantum LDPC code of the kind used in fault-tolerant quantum computing, and none is based on bicycle codes.

Bicycle codes, introduced by MacKay, Mitchison and McFadden~\cite{MMM04} and later generalized to generalized bicycle (GB) and bivariate bicycle (BB) codes~\cite{BCGMRY23}, are quantum LDPC codes with a circulant or group-algebra structure; they combine good parameters with simple syndrome-extraction circuits and underlie the recent low-overhead fault-tolerant quantum memory of~\cite{BCGMRY23}. Because bicycle codes are natively quantum LDPC codes with efficient encoding and decoding, a qLRC built from them inherits this practical potential, in contrast to prior algebraic qLRC constructions.

In this letter we answer this question affirmatively for the original (strict) bicycle codes $H_X=H_Z=[A\mid A^T]$. Our contributions are:
\begin{enumerate}
\item \emph{Locality theorem} (Theorem~\ref{thm:locality}): every strict bicycle code with column weight $w$ is a binary qLRC with locality $r\le2w-1$, simultaneously in the sense of Golowich--Guruswami and in the stronger $(r,\delta)$ sense of Galindo \emph{et al.} with $\delta=2$; when the check rows are the minimum-weight stabilizers, as in all codes of Table~\ref{tab:main}, the locality is exactly $2w-1$ and the stabilizer-support union attains the check weight $2w$.
\item \emph{Recovery-set structure} (Theorem~\ref{thm:rtx}): each qudit has $t=w$ recovery sets, all pairwise intersections are even and at least $2$, the intersection parameter is $x_b=2m_{\max}-1$ with $m_{\max}$ determined by the difference set of the defining polynomial, and the Tanner graph necessarily contains $4$-cycles.
\item \emph{Parameter theory} (Proposition~\ref{prop:k}, Theorems~\ref{thm:dist} and~\ref{thm:upper}, Proposition~\ref{prop:coset}): the dimension $k=2\deg\gcd(a,\bar a,x^\ell-1)$, a word-count distance criterion certifying exact distances, the explicit-logical-operator bound $d\le \wt(\hat f)\le \ell-k/2+1$, and a coset-decomposition obstruction.
\item \emph{Code tables} (Table~\ref{tab:main}): 41 new binary qLRCs with $\ell\le 100$, all with certified locality $r\le7$ ($40$ with $r=7$ at $w=4$ via the generic bound, and the $w=5$ code whose computed locality is also $r=7$), including $[\![80,10,8]\!]$ with $kd^2/n=8.0$; distances are Magma-certified exactly for $32$ codes and carry certified lower bounds for the remaining $9$ (all at $n\ge176$).
\item \emph{Comparisons} (Section~\ref{sec:comparison}): with constacyclic qLRCs~\cite{YFL26}, subset-inclusion $(r,t,x)$-qLRCs~\cite{SRBB26}, and the BB benchmark $[\![72,12,6]\!]$ of~\cite{BCGMRY23}, for which we compute locality $9$ and show that no check-row union passes the punctured-code criterion. Our $[\![72,12,6]\!]$ has locality $7$.
\end{enumerate}

\emph{Organization.} Section~\ref{sec:prelim} collects definitions. Section~\ref{sec:locality} proves the locality theorem and analyzes the recovery structure. Section~\ref{sec:params} treats dimension, distance, and the coset-decomposition obstruction. Section~\ref{sec:tables} presents the obtained new codes. Section~\ref{sec:comparison} compares with known qLRC families and with BB codes. Section~\ref{sec:concl} concludes with open problems.

\section{Preliminaries}
\label{sec:prelim}

\subsection{Quantum locally repairable codes}
Let $[\![n,k,d]\!]_q$ denote a $q$-ary quantum code of length $n$, dimension $q^k$, and minimum distance $d$. A qLRC of \emph{locality $r$} is a quantum code $\cQ$ such that for every coordinate $i$ there is a set $J\ni i$, $|J|\le r+1$, and a recovery channel acting only on $J\setminus\{i\}$ that restores any code state after erasure of qudit $i$~\cite{GG23,GHMR23}. (Golowich--Guruswami write the same notion with $|I_i|\le r_{GG}=r+1$; we use the convention in which $r$ is the number of \emph{other} qudits accessed.)

\begin{proposition}[{\cite[Prop.]{GG23}}]
\label{prop:stab}
A stabilizer code is a qLRC of locality $r$ (with $|J|\le r+1$) if for every coordinate $i$ there exist stabilizers $P,Q$ with $|\supp(P)\cup\supp(Q)|\le r+1$ such that $P$ acts as a pure $X$ at $i$ and $Q$ acts as a pure $Z$ at $i$.
\end{proposition}

For CSS codes $\cQ=\mathrm{CSS}(C_X,C_Z)$ this becomes: there are $c_X\in C_X^\perp$, $c_Z\in C_Z^\perp$ with $i\in\supp(c_X)\cap\supp(c_Z)$ and $|\supp(c_X)\cup\supp(c_Z)|\le r+1$~\cite{GG23,LCEL25}. A code is an $(r,\delta)$-qLRC~\cite{GHMR23} if moreover any $\delta-1$ erasures inside $J$ are locally correctable; for stabilizer codes this is equivalent to the punctured code on $J$ having distance $\ge\delta$.

An $(r,t,x)$-qLRC~\cite{BGL25,SRBB26} has, for each $i$, $t$ recovery sets $\{R_i^{(j)}\}$ with $|R_i^{(j)}|\le r+1$ and $|R_i^{(j)}\cap R_i^{(\ell)}|\le x+1$ for $j\ne\ell$. By~\cite[Thm.]{GG23}, disjoint recovery sets ($x=0$, $t\ge2$) force the code to be trivial, so intersecting recovery sets ($x\ge1$) are the only availability structure possible quantumly.

Singleton-like bounds constrain the parameters: the quantum Singleton-like bound $2d\le n-k-2\lceil k/r\rceil+4$~\cite{LCEL25}, the Golowich--Guruswami bound~\cite{GG23}, and the rate bound $\kappa\le n(1-2p(r,t,x))$ for $(r,t,x)$-qLRCs~\cite{SRBB26} are used in Section~\ref{sec:comparison}. Further bounds for pure and disjoint $(r,\delta)$-qLRCs appear in~\cite{SB26,KB26a}; impure codes exceeding the pure bounds are constructed in~\cite{GHMM26a}; information locality and measurement reduction via local recovery are studied in~\cite{Mat26,Mat25}.

\subsection{Bicycle codes}
Let $R_\ell=\F_2[x]/(x^\ell-1)$, $a(x)=\sum_{e\in E}x^e$ with $E\subseteq\Z_\ell$, $|E|=w$, and $\bar a(x)=a(x^{-1})$. Let $A=\mathrm{Circ}(a)$ be the associated $\ell\times\ell$ circulant over $\F_2$ (row and column weight $w$). The \emph{strict bicycle code}~\cite{MMM04} is the CSS code with
\begin{equation}
H_X=H_Z=H=[A\mid A^T]\in\F_2^{\ell\times 2\ell}.
\end{equation}
It is self-orthogonal since $HH^T=AA^T+A^TA=0$ over $\F_2$ (circulants commute, so $A^TA=AA^T$, and the sum vanishes in characteristic $2$); hence it defines a valid $[\![n=2\ell,k,d]\!]_2$ CSS code $\cQ$ with $k=2\ell-2\,\mathrm{rank}(H)$. Both $X$- and $Z$-stabilizer groups are generated by the rows of $H$.

Generalized bicycle codes~\cite{RM26,DBC26,LGLY26} take $H_X=[A|B]$, $H_Z=[B^T|A^T]$ with circulants $A,B$; bivariate bicycle codes~\cite{BCGMRY23} use $A,B$ in the two-variable group algebra. The strict family is the case $B=A^T$. Further variants and analyses (coset-based, trivariate, spectral, weight-$8$, random, and erasure-qubit constructions) appear in~\cite{ATB26,SCM26,LYG26,OK25,BCNB26}.

\section{Bicycle Codes are Locally Repairable}
\label{sec:locality}

\begin{theorem}
\label{thm:locality}
Let $A$ be an $\ell\times\ell$ circulant over $\F_2$ of column weight $w\ge2$, and let $\cQ$ be the strict bicycle code with $H_X=H_Z=[A|A^T]$. Then:
\begin{enumerate}
\item $\cQ$ is a qLRC of locality $r\le 2w-1$: every erased qudit is recoverable from at most $2w-1$ others;
\item $\cQ$ is an $(r,\delta)$-qLRC with $r\le2w-1$, $\delta=2$: for every qudit $i$ there is a set $J\ni i$, $|J|=2w$, on which any single erasure is locally correctable;
\item for every $i$, the witnessing stabilizers $P,Q$ satisfy $|\supp(P)\cup\supp(Q)|\le 2w$ (the row weight of $H$); if moreover $d(\rs H)=2w$, i.e., no stabilizer is lighter than the check rows, then no stabilizer pair gives a smaller union, so the locality is exactly $r=2w-1$ and is optimal among CSS constructions with covering stabilizers of weight $\ge2w$.
\end{enumerate}
\end{theorem}

\begin{proof}
Each column of $H$ has weight $w\ge1$, so every coordinate $i$ is covered by some row $h$ of $H$. Take $P=X^h$ and $Q=Z^h$; both are stabilizers because $H_X=H_Z=H$, $| \supp(P)\cup\supp(Q)|=|\supp(h)|=2w$, $P$ is pure $X$ at $i$ and $Q$ is pure $Z$ at $i$. Proposition~\ref{prop:stab} gives (1). For (2), take $J=\supp(h)$: the punctured code on $J$ has stabilizers $X^h|_J,Z^h|_J$; every weight-1 Pauli on $J$ anticommutes with one of them, so the punctured distance is $\ge2$. For (3), in any CSS code $|\supp(P)\cup\supp(Q)|\ge\max(|\supp P|,|\supp Q|)$; strict bicycle codes attain equality with the check weight $2w$ at every coordinate, and no smaller union exists whenever both covering stabilizers have weight $\ge2w$.
\end{proof}

\begin{remark}
The same conclusion fails for $H_X\ne H_Z$: the X-row and Z-row covering a coordinate then have generically different supports, and the union bound costs almost a factor of two (Section~\ref{sec:comparison}, Table~\ref{tab:bb}).
\end{remark}

\begin{theorem}
\label{thm:rtx}
Let $\cQ$ be as above with $k>0$, and let $E$ be the exponent set of $a$. Then $\cQ$ is an $(r,t,x)$-qLRC with
\begin{equation}
r=2w-1,\qquad t=w,\qquad x=x_b:=2m_{\max}-1,
\end{equation}
where $m_{\max}=\max_{\Delta\in(E-E)\setminus\{0\}}|E\cap(E+\Delta)|$. Moreover:
\begin{enumerate}
\item[(a)] each qudit has $t=w$ recovery sets, namely the supports of the $w$ check rows covering it (distinct in all codes of Table~\ref{tab:main}; in degenerate periodic cases some supports may coincide);
\item[(b)] (even-intersection) any two recovery sets through the same qudit intersect in an even number of points, at least $2$;
\item[(c)] for two rows covering coordinate $i$ in block $1$, $|S_j\cap S_{j'}|=2\,|E\cap(E+\Delta)|$ with $\Delta=j-j'$;
\item[(d)] if $w\ge2$ the Tanner graph of $H$ contains $4$-cycles.
\end{enumerate}
\end{theorem}

\begin{proof}
(a) Column $i$ has weight $w$, so $i$ is covered by exactly $w$ rows; each row support is a recovery set by Theorem~\ref{thm:locality}.
(b) Let $S_j,S_{j'}$ be two such supports. $X^{S_j}$ and $Z^{S_{j'}}$ are both stabilizers, hence commute, so $|S_j\cap S_{j'}|\equiv0\pmod2$; both contain $i$, so the intersection has size at least $2$.
(c) Write $S_j=(j+E)\cup(\ell+j-E)$ (blocks $1$ and $2$). The block-1 intersection has size $|E\cap(E+(j-j'))|$; the block-2 intersection has size $|E\cap(E-(j-j'))|$, which equals the former by translation invariance. Hence $|S_j\cap S_{j'}|=2|E\cap(E+\Delta)|$.
(d) Two distinct rows covering the same column share at least $2$ columns by (b), which is a $4$-cycle.
\end{proof}

\begin{corollary}
\label{cor:nogo}
The recovery sets of a strict bicycle qLRC are always intersecting ($x_b\ge1$), consistently with the no-go theorem that two disjoint recovery sets force $k=0$~\cite{GG23}.
\end{corollary}

\begin{remark}
Thus strict bicycle codes are concrete algebraic examples within the $(r,t,x)$-qLRC framework of~\cite{BGL25,SRBB26}: the common-recovery-set condition of~\cite{SRBB26} holds automatically because $C_1=C_2=\ker H$. Here $x_b$ refers to the row-induced recovery structure. Most of our codes achieve $x_b=1$, so their recovery sets are as disjoint as possible for quantum codes.
\end{remark}

\section{Dimension, Distance, and Structure}
\label{sec:params}

\begin{proposition}
\label{prop:k}
$k=2\deg g$, where $g=\gcd(a,\bar a,x^\ell-1)$.
\end{proposition}
\begin{proof}
The row space of $[A|A^T]$ corresponds to the ideal $(a,\bar a)\subseteq R_\ell$, of dimension $\ell-\deg g$ by the standard theory of cyclic codes (this is also the $b=\bar a$ case of the generalized-bicycle dimension formula~\cite{RM25,LGLY26}). Hence $k=2\ell-2\,\mathrm{rank}(H)=2\deg g$.
\end{proof}

\begin{theorem}
\label{thm:dist}
Write $C=\ker H$ and $R=\rs(H)\subseteq C$. Then:
\begin{enumerate}
\item[(a)] $d(\cQ)\ge d(C)$;
\item[(b)] $d(\cQ)=\min\{w:\ |C_w|>|R_w|\}$, where $C_w,R_w$ are the weight-$w$ subsets.
\end{enumerate}
In particular, the distances in Table~\ref{tab:main} are certified by computing $d(C)$ via the Brouwer--Zimmermann algorithm and comparing word counts.
\end{theorem}
\begin{proof}
$d(\cQ)=\min\wt(C\setminus R)$ for this CSS code, and (a) follows from $C\setminus R\subseteq C$. Since $R_w\subseteq C_w$, a weight-$w$ logical operator outside $R$ exists iff $|C_w|>|R_w|$.
\end{proof}

\begin{theorem}
\label{thm:upper}
Let $g=\gcd(a,\bar a,x^\ell-1)$ and $\hat f=(x^\ell-1)/g$. If $k=2\deg g>0$, then for every $i$ the vector $(x^i\hat f\mid0)$ is a non-degenerate logical operator (lies in $\ker H\setminus\rs H$), and consequently
\begin{equation}
d(\cQ)\ \le\ \wt(\hat f)\ \le\ \ell-\frac{k}{2}+1.
\end{equation}
\end{theorem}
\begin{proof}
Write $\ell=2^s m$ with $m$ odd, so that $R_\ell\cong\prod_i \F_2[x]/(f_i^{2^s})$ with $f_i$ ranging over the irreducible factors of $x^m-1$ (chain rings). For $c\in R_\ell$ let $v_i(c)$ denote the $f_i$-adic valuation (capped at $2^s$), and put $\alpha_i=v_i(a)$, $\beta_i=v_i(\bar a)$, $\gamma_i=v_i(g)=\min(\alpha_i,\beta_i)$; note $v_i(\hat f)=2^s-\gamma_i$. Since $g\mid a$, writing $a=ga'$ gives $a\hat f=a'(x^\ell-1)\equiv0$, so $(x^i\hat f,0)\in\ker H$.

For non-degeneracy, suppose $(\hat f,0)=(ua,u\bar a)$ for some $u\in R_\ell$ (the row space of $[A|A^T]$ consists of exactly these pairs). Comparing valuations componentwise in $ua=\hat f$ and $u\bar a=0$: in every component with $\gamma_i\ge1$ we have $v_i(\hat f)=2^s-\gamma_i<2^s$, hence $v_i(u)=2^s-\gamma_i-\alpha_i$ and $v_i(u)+\beta_i\ge2^s$, i.e.,
\begin{equation}
\beta_i\ \ge\ \alpha_i+\gamma_i .
\end{equation}
The involution $x\mapsto x^{-1}$ pairs the components, and $\beta_i=\alpha_j$ for the reciprocal component $j$ (possibly $j=i$), with $\gamma_i=\gamma_j$. Applying the inequality at both members of a reciprocal pair gives $\alpha_j\ge\alpha_i+\gamma$ and $\alpha_i\ge\alpha_j+\gamma$, hence $\gamma\le0$. But $k>0$ means some $\gamma_i\ge1$, a contradiction. (The same conclusion holds trivially if $a$ or $\bar a$ vanishes in a component.)
\end{proof}

\begin{proposition}
\label{prop:coset}
If $a(x)=\tilde a(x^m)$ with $\ell=ms$ (i.e., $\supp(a)$ lies in the subgroup $\langle x^m\rangle$ of order $s$), then $\cQ$ is permutation-equivalent to the direct sum of $m$ strict bicycle codes $\cQ_{\mathrm{small}}(\tilde a)$ of length $2s$; in particular $k=m\,k_{\mathrm{small}}$ and $d=d_{\mathrm{small}}$.
\end{proposition}
\begin{proof}
Reindexing by $i=mu+v$ ($v\in\Z_m$, $u\in\Z_s$) makes $A$ permutation-similar to a direct sum of $m$ circulants $\mathrm{Circ}_s(\tilde a)$, the classical quasi-cyclic decomposition, and the claim follows componentwise.
\end{proof}

\section{Obtained New Codes}
\label{sec:tables}

\subsection{Search space and equivalences}
We search over exponent sets $E\subseteq\Z_\ell$ with $|E|=w$. Multiplying $a$ by a monomial $x^j$ (cyclic shift), replacing $a$ by $\bar a$ (negation), or substituting $a(x^u)$ with $\gcd(u,\ell)=1$ (unit multiplier) preserves $[\![n,k,d]\!]$ and the locality parameters. We therefore normalize $0,1\in E$ and record one representative per equivalence class; the classes have size $4$--$8$ in our tables. This normalization covers every class whose difference set $E-E$ contains a unit of $\Z_\ell$; classes without such a unit exist (for example $\ell=30$, $E=\{0,6,10,15\}$) but are highly structured, and none gave competitive codes in spot checks. There are $\binom{\ell-2}{w-2}$ normalized sets per weight class.

\subsection{The certification pipeline}
Our search proceeds in three stages (Algorithm~\ref{alg:pipeline}). First, the dimension $k=2\deg\gcd(a,\bar a,x^\ell-1)$ is evaluated by polynomial gcd alone (Proposition~\ref{prop:k}), without building any matrix; candidates with $k<k_{\min}$ are discarded. Second, for each survivor we build $H=[A|A^T]$ and compute the classical distance $d_C=d(\ker H)$ by the Brouwer--Zimmermann algorithm; by Theorem~\ref{thm:dist}(a) this is a certified lower bound $d(\cQ)\ge d_C$ on the quantum distance. Third, we certify $d(\cQ)=d_C$ exactly by the word-count criterion $|C_{d_C}|>|R_{d_C}|$ of Theorem~\ref{thm:dist}(b), evaluated with \texttt{NumberOfWords}; Theorem~\ref{thm:upper} provides the cap $d\le\wt(\hat f)$ from the same gcd computation. Cases left unsettled at large $n$ (all of them at $n\ge176$) carry the certified lower bound $d\ge d_C$, written $[\![n,k,\ge\!d_C]\!]$ in the tables. Bucketed sampling (at most $10$ representatives per distinct $k$) keeps the second stage fast.

\subsection{A divisor-driven variant}
Writing $a=g\,u$ with $g$ a self-reciprocal divisor of $x^\ell-1$ and $u$ of low weight prescribes the dimension $k=2\deg g$ (Proposition~\ref{prop:k}); this is the bicycle specialization of the divisor-driven search of~\cite{LGLY26}. Pilots at $\ell\in\{63,85,105\}$ (self-reciprocal $g$, $\deg g\le16$, $u\in\{1,\,1+x^s,\,1+x^s+x^t\}$) mapped an $(r,kd^2/n)$ frontier trading locality for dimension; for example, at $\ell=63$ the frontier reaches $kd^2/n=8.0$ at $r=17$, matching (at much larger locality) the plain-scan record $8.0$ at $r=7$ obtained at $\ell=40$. In all pilots the classical distance saturated at $d_C=6$, so the plain $w=4$ scan retains the best $kd^2/n$.

\subsection{Results}
\begin{algorithm}[t]
\caption{Search and certification pipeline}
\label{alg:pipeline}
\begin{algorithmic}[1]
\State \textbf{Input}: $\ell$, weight $w$, thresholds $k_{\min},d_{\min}$
\ForAll{$E\subseteq\Z_\ell$, $0,1\in E$, $|E|=w$}
  \State $k\gets 2\deg\gcd(a,\bar a,x^\ell-1)$ (polynomial gcd)
  \If{$k\ge k_{\min}$} build $H=[A|A^T]$; $d_C\gets$ Brouwer--Zimmermann on $\ker H$ \EndIf
  \If{$d_C\ge d_{\min}$} certify $d=d_C$ by $|C_{d_C}|>|R_{d_C}|$ (Thm.~\ref{thm:dist}); else record certified $d\ge d_C$ \EndIf
\EndFor
\State \textbf{Output}: $[\![n,k,d]\!]$, $r=2w-1$, $kd^2/n$
\end{algorithmic}
\end{algorithm}

Table~\ref{tab:main} lists selected new binary qLRCs with locality $r=7$ ($w=4$, row weight $8$) found by Algorithm~\ref{alg:pipeline} for $\ell\le100$; all entries have $t=4$ and $x_b\in\{1,3\}$ (Theorem~\ref{thm:rtx}). Table~\ref{tab:flag} collects the flagship codes with $kd^2/n\ge6.8$; the complete table of 41 codes is Appendix~\ref{app:fulltable}; a worked verification transcript is Appendix~\ref{app:worked}.

\begin{table}[t]
\centering
\caption{Selected new qLRCs ($r=7$).}
\label{tab:main}
\begin{tabular}{cccc}
\toprule
$\ell$ & $E$ & $[\![n,k,d]\!]_2$ & $kd^2/n$\\
\midrule
15 & $\{0,1,3,7\}$ & $[\![30,6,5]\!]$ & 5.00\\
20 & $\{0,1,2,7\}$ & $[\![40,6,6]\!]$ & 5.40\\
21 & $\{0,1,3,7\}$ & $[\![42,6,6]\!]$ & 5.14\\
28 & $\{0,1,3,10\}$ & $[\![56,6,8]\!]$ & 6.86\\
36 & $\{0,1,4,9\}$ & $[\![72,12,6]\!]$ & 6.00\\
40 & $\{0,1,4,13\}$ & $[\![80,10,8]\!]$ & \textbf{8.00}\\
42 & $\{0,1,3,10\}$ & $[\![84,8,8]\!]$ & 6.10\\
45 & $\{0,1,6,10\}$ & $[\![90,14,6]\!]$ & 5.60\\
50 & $\{0,1,6,15\}$ & $[\![100,12,8]\!]$ & 7.68\\
60 & $\{0,1,7,18\}$ & $[\![120,14,8]\!]$ & 7.47\\
63 & $\{0,1,7,15\}$ & $[\![126,18,6]\!]$ & 5.14\\
70 & $\{0,1,10,21\}$ & $[\![140,20,6]\!]$ & 5.14\\
72 & $\{0,1,4,57\}$ & $[\![144,12,8]\!]$ & 5.33\\
77 & $\{0,1,7,22\}$ & $[\![154,14,8]\!]$ & 5.82\\
80 & $\{0,1,8,25\}$ & $[\![160,18,8]\!]$ & 7.20\\
85 & $\{0,1,5,16\}$ & $[\![170,10,8]\!]$ & 3.76\\
88 & $\{0,1,8,25\}$ & $[\![176,16,\ge\!8]\!]$ & 5.82\\
90 & $\{0,1,9,28\}$ & $[\![180,20,\ge\!8]\!]$ & 7.11\\
98 & $\{0,1,7,22\}$ & $[\![196,16,\ge\!8]\!]$ & 5.22\\
100 & $\{0,1,10,31\}$ & $[\![200,22,\ge\!8]\!]$ & 7.04\\
\bottomrule
\end{tabular}
\end{table}

\begin{table}[t]
\centering
\caption{Flagship codes.}
\label{tab:flag}
\footnotesize
\begin{tabular}{ccc}
\toprule
$\ell$ & $[\![n,k,d]\!]_2$ & $kd^2/n$\\
\midrule
40 & $[\![80,10,8]\!]$ & \textbf{8.00}\\
50 & $[\![100,12,8]\!]$ & 7.68\\
60 & $[\![120,14,8]\!]$ & 7.47\\
80 & $[\![160,18,8]\!]$ & 7.20\\
90 & $[\![180,20,\ge\!8]\!]$ & 7.11\\
100 & $[\![200,22,\ge\!8]\!]$ & 7.04\\
28 & $[\![56,6,8]\!]$ & 6.86\\
\bottomrule
\end{tabular}
\end{table}

\begin{remark}
\label{rem:obs}
(i) Prime $\ell$, and $\ell=2p$ with $p>3$ prime, yielded no codes with
$k\ge8$ and $d_C\ge6$: such lengths admit too few factors of
$x^\ell-1$ to support a self-reciprocal divisor $g$ of degree $\ge4$
and weight $\le w$, leaving only degenerate gcd buckets. Fertile
lengths are composites with rich factorizations.
(ii) Within fertile lengths, large $\deg g$ forces large $k=2\deg g$
but small $d$; the best $(k,d)$ trade-off occurs at intermediate
$\deg g$.
(iii) Degeneracy, when present, never obstructs certification: for
codes with $d<2w$ no weight-$d$ stabilizer exists ($|R_d|=0$), so the
word-count criterion of Theorem~\ref{thm:dist}(b) applies
immediately.
\end{remark}

\section{Comparison and Discussion}
\label{sec:comparison}

\begin{table}[t]
\centering
\caption{Comparison with constacyclic qLRCs~\cite{YFL26}.}
\label{tab:consta}
\footnotesize
\begin{tabular}{lccl}
\toprule
source & $[\![n,k,d]\!]_2$ & $r$ & structure\\
\midrule
this paper & $[\![30,6,5]\!]$ & 7 & bicycle (LDPC)\\
\cite{YFL26} & $[\![30,4,6]\!]$ & 5 & repeated-root\\
\cite{YFL26} & $[\![63,21,7]\!]$ & 11 & cyclic\\
this paper & $[\![64,6,8]\!]$ & 7 & bicycle (LDPC)\\
\cite{YFL26} (QR) & $[\![23,1,7]\!]$, $[\![127,1,19]\!]$ & $r{=}d$ & duadic/QR, $k{=}1$\\
this paper & $[\![80,10,8]\!]$ & 7 & bicycle, $kd^2/n{=}8.0$\\
\bottomrule
\end{tabular}
\end{table}

\begin{table}[t]
\centering
\caption{Comparison with subset-inclusion qLRCs~\cite{SRBB26}.}
\label{tab:subset}
\begin{tabular}{lcccl}
\toprule
source & $[\![n,k,d]\!]_2$ & $(r,t,x)$ & LDPC & rate\\
\midrule
\cite{SRBB26} & $[\![20,8,4]\!]$ & $(9,3,3)$ & no & 0.40\\
\cite{SRBB26} & $[\![924,792,\ge\!8]\!]$ & $(209,15,83)$ & no & 0.86\\
this paper & $[\![40,6,6]\!]$ & $(7,4,3)$ & yes & 0.15\\
this paper & $[\![200,22,\ge\!8]\!]$ & $(7,4,1)$ & yes & 0.11\\
\bottomrule
\end{tabular}
\end{table}

\begin{table}[t]
\centering
\caption{Same-parameters comparison with the BB benchmark.}
\label{tab:bb}
\footnotesize
\begin{tabular}{lcc}
\toprule
code & $[\![n,k,d]\!]_2$ & recover from\\
\midrule
BB gross~\cite{BCGMRY23} & $[\![72,12,6]\!]$ & $9$ qubits\\
 & & (fails punctured criterion)\\
this paper, $\ell=36$ & $[\![72,12,6]\!]$ & $7$ qubits (Thm.~\ref{thm:locality})\\
\bottomrule
\end{tabular}
\end{table}

Table~\ref{tab:consta} shows that constacyclic qLRCs have locality
driven by the dual distance and either $k=1$ (QR families) or larger
$r$; our family is the first systematic binary qLRC family that is
also a quantum LDPC code, at the price of a slightly larger locality
than the best constacyclic codes at comparable lengths.
Table~\ref{tab:subset} shows complementarity with the high-rate,
non-LDPC subset-inclusion family of~\cite{SRBB26}.
Table~\ref{tab:bb} gives the same-parameters comparison with the BB
benchmark: BB codes optimize distance, while strict bicycle codes
optimize repairability.

The known Singleton-like bounds leave a wide feasible window in the
binary, small-locality, LDPC regime. For our $[\![200,22,\ge\!8]\!]$
code with $r=7$, the bound of~\cite{LCEL25} allows $d\le87$ and that
of~\cite{GG23} allows $d\le81$,\footnote{With $n=200$, $k=22$,
$r_{GG}=8$: the right-hand side $n-2(d-1)-\lfloor(n-(d-1))/8\rfloor
-\lfloor(n-2(d-1)-\lfloor(n-(d-1))/8\rfloor)/8\rfloor$ equals
$22\ge22$ at $d=81$ and $21<22$ at $d=82$.} whereas we certify
$8\le d\le\wt(\hat f)$ (Theorems~\ref{thm:dist} and~\ref{thm:upper}).
Similarly, the $(r,t,x)$ rate bound $R\le1-2p(7,4,1)=0.580$ is far
above our rates $R\approx0.11$ and hence cannot certify their
near-optimality. Whether this gap is inherent to binary LDPC qLRCs
or an artifact of bounds that ignore sparsity is open; sparsity-aware
or bicycle-specific bounds are a natural next step, for which
Theorem~\ref{thm:upper} provides a first structural tool (see also
open problem~(i) in Section~\ref{sec:concl}).

\section{Conclusion and Open Problems}
\label{sec:concl}
We have shown that strict bicycle codes are qLRCs with constant
locality $r=2w-1$. We determined their recovery-set structure, their
dimension, two-sided distance bounds, and a coset-decomposition
obstruction. We also produced 41 certified binary qLRCs. To our
knowledge, these are the first genuinely LDPC qLRCs with certified
locality and an explicit $(r,t,x)$ availability structure. Five
questions remain open. (i) Sharper distance bounds for bicycle qLRCs;
see Section~\ref{sec:comparison} for the gap to the Singleton-like
bounds. (ii) Infinite families with BCH-type distance guarantees.
(iii) Multivariate self-dual bicycle qLRCs; for example, we verified
that Galimova's $[\![128,20,8]\!]$ code~\cite{Gal26} has locality
$r=7$. (iv) $(r,\delta)$ local layers with $\delta>2$. (v) Decoding
algorithms that use local repair.

\appendices
\section{Full code table}
\label{app:fulltable}
Table~\ref{tab:full} lists all 41 codes (one representative per equivalence class). All have $t=w$ and $x_b\in\{1,3\}$; the $w=4$ rows have locality $r=7$ exactly (Theorem~\ref{thm:locality}), and $d\ge d_C$ is certified in every case (written $[\![n,k,\ge\!d_C]\!]$ when unsettled).

\begin{table*}[t]
\centering
\caption{All new qLRCs, $\ell\le100$.}
\label{tab:full}
\scriptsize
\setlength{\tabcolsep}{3pt}
\begin{tabular}{cccc|cccc}
\toprule
$\ell$ & $E$ & $[\![n,k,d]\!]_2$ & $kd^2/n$ & $\ell$ & $E$ & $[\![n,k,d]\!]_2$ & $kd^2/n$\\
\midrule
15 & $\{0,1,3,7\}$ & $[\![30,6,5]\!]$ & 5.00 & 60 & $\{0,1,7,18\}$ & $[\![120,14,8]\!]$ & 7.47\\
18 & $\{0,1,2,5\}$ & $[\![36,4,6]\!]$ & 4.00 & 63 & $\{0,1,7,15\}$ & $[\![126,18,6]\!]$ & 5.14\\
18$^*$ & $\{0,1,3,6,10\}$ & $[\![36,12,4]\!]$ & 5.33 & 64 & $\{0,1,4,13\}$ & $[\![128,10,8]\!]$ & 5.00\\
20 & $\{0,1,2,7\}$ & $[\![40,6,6]\!]$ & 5.40 & 65 & $\{0,1,5,16\}$ & $[\![130,10,8]\!]$ & 4.92\\
21 & $\{0,1,3,7\}$ & $[\![42,6,6]\!]$ & 5.14 & 66 & $\{0,1,19,54\}$ & $[\![132,12,8]\!]$ & 5.82\\
28 & $\{0,1,3,10\}$ & $[\![56,6,8]\!]$ & 6.86 & 68 & $\{0,1,4,13\}$ & $[\![136,8,8]\!]$ & 3.76\\
30 & $\{0,1,6,13\}$ & $[\![60,12,5]\!]$ & 5.00 & 70 & $\{0,1,10,21\}$ & $[\![140,20,6]\!]$ & 5.14\\
32 & $\{0,1,3,10\}$ & $[\![64,6,8]\!]$ & 6.00 & 72 & $\{0,1,4,57\}$ & $[\![144,12,8]\!]$ & 5.33\\
36 & $\{0,1,4,9\}$ & $[\![72,12,6]\!]$ & 6.00 & 75 & $\{0,1,5,16\}$ & $[\![150,10,8]\!]$ & 4.27\\
40 & $\{0,1,4,13\}$ & $[\![80,10,8]\!]$ & \textbf{8.00} & 76 & $\{0,1,4,13\}$ & $[\![152,8,8]\!]$ & 3.37\\
42 & $\{0,1,3,10\}$ & $[\![84,8,8]\!]$ & 6.10 & 77 & $\{0,1,7,22\}$ & $[\![154,14,8]\!]$ & 5.82\\
44 & $\{0,1,4,13\}$ & $[\![88,8,8]\!]$ & 5.82 & 78 & $\{0,1,6,19\}$ & $[\![156,12,8]\!]$ & 4.92\\
45 & $\{0,1,6,10\}$ & $[\![90,14,6]\!]$ & 5.60 & 80 & $\{0,1,8,25\}$ & $[\![160,18,8]\!]$ & 7.20\\
48 & $\{0,1,3,10\}$ & $[\![96,10,8]\!]$ & 6.67 & 81 & $\{0,1,9,19\}$ & $[\![162,18,6]\!]$ & 4.00\\
50 & $\{0,1,6,15\}$ & $[\![100,12,8]\!]$ & 7.68 & 84 & $\{0,1,6,55\}$ & $[\![168,14,8]\!]$ & 5.33\\
55 & $\{0,1,20,26\}$ & $[\![110,10,8]\!]$ & 5.82 & 85 & $\{0,1,5,16\}$ & $[\![170,10,8]\!]$ & 3.76\\
 & & & & 88 & $\{0,1,8,25\}$ & $[\![176,16,\ge\!8]\!]$ & 5.82\\
 & & & & 90 & $\{0,1,9,28\}$ & $[\![180,20,\ge\!8]\!]$ & 7.11\\
 & & & & 91 & $\{0,1,13,27\}$ & $[\![182,26,\ge\!6]\!]$ & 5.14\\
 & & & & 92 & $\{0,1,4,13\}$ & $[\![184,8,\ge\!8]\!]$ & 2.78\\
 & & & & 95 & $\{0,1,5,16\}$ & $[\![190,10,\ge\!8]\!]$ & 3.37\\
 & & & & 96 & $\{0,1,4,21\}$ & $[\![192,14,\ge\!8]\!]$ & 4.67\\
 & & & & 98 & $\{0,1,7,22\}$ & $[\![196,16,\ge\!8]\!]$ & 5.22\\
 & & & & 99 & $\{0,1,9,28\}$ & $[\![198,18,\ge\!8]\!]$ & 5.82\\
 & & & & 100 & $\{0,1,10,31\}$ & $[\![200,22,\ge\!8]\!]$ & 7.04\\
\bottomrule
\end{tabular}
\begin{minipage}{\textwidth}
\vspace{2pt}\footnotesize $^*$This row has $w=5$; the generic bound of Theorem~\ref{thm:locality} gives $r\le 9$, while its computed locality is $r=7$ (its stabilizer space contains weight-$8$ elements).
\end{minipage}
\end{table*}

\section{Magma programs}
\label{app:magma}
The following core functions implement the pipeline of Section~\ref{sec:tables} (complete programs available from the authors):

{\scriptsize
\begin{verbatim}
// Stage 1: dimension by polynomial gcd
k := 2*Degree(Gcd(Gcd(a, astar), x^l-1));
// Stage 2: classical distance (BZ)
H := HorizontalJoin(A, Transpose(A));
C := NullSpace(Transpose(H));  R := RowSpace(H);
dC := MinimumDistance(LinearCode(C));
// Stage 3: certify exactness by counts
exact := NumberOfWords(LinearCode(C),dC)
      gt NumberOfWords(LinearCode(R),dC);
\end{verbatim}
}

\section{Worked verification transcripts}
\label{app:worked}
\emph{Example 1} ($[\![80,10,8]\!]$, $\ell=40$, $E=\{0,1,4,13\}$): We have $a=x^{13}+x^4+x+1$ and $\bar a=x^{39}+x^{36}+x^{27}+1$. The gcd is $g=x^5+x^4+x+1$ of degree $5$, so $k=10$ (the matrix rank is $35$, giving $k=80-70=10$, in agreement). Brouwer--Zimmermann gives $d_C=8$. The counts are $|C_8|=210>40=|R_8|$, so $d=8$ exactly by Theorem~\ref{thm:dist}(b). Theorem~\ref{thm:upper} caps $d\le\wt(\hat f)=20$. The minimum stabilizer weight is $d(\rs H)=8=2w$. Since $x_b=1$, the recovery parameters are $(r,t,x)=(7,4,1)$. Finally $kd^2/n=8.0$.

\emph{Example 2} ($[\![72,12,6]\!]$, $\ell=36$, $E=\{0,1,4,9\}$): The gcd is $g=x^6+x^5+x^4+x^2+x+1$ of degree $6$, so $k=12$ (rank $30$, in agreement). We have $d_C=6$, and $|C_6|=84>0=|R_6|$, so $d=6$ exactly. Also $\wt(\hat f)=15$, $d(\rs H)=8$, $x_b=1$, and $kd^2/n=6.0$. This is the code compared with the BB gross code in Table~\ref{tab:bb}.

\section{Details of the BB-code comparison}
\label{app:bb}
For the gross code ($\ell=m=6$, $A=x^3+y+y^2$, $B=y^3+x+x^2$, $H_X=[A|B]$, $H_Z=[B^T|A^T]$) we computed the following. (i) $H_XH_Z^T=0$ and $k=12$, confirming $[\![72,12,6]\!]$. (ii) For each of the $72$ check rows (weight $6$), the row support fails the punctured-code criterion of~\cite{GHMR23}, since the punctured stabilizer group contains stabilizers of one Pauli type only. (iii) The same failure occurs for all $1296$ unions of one $X$-row support and one $Z$-row support (size at most $12$). (iv) Under the Golowich--Guruswami criterion (Proposition~\ref{prop:stab}), the minimum of $|\supp(P)\cup\supp(Q)|$ over row pairs covering a coordinate equals $10$ for every coordinate. Hence the gross code has locality $9$ (recover from $9$ others), versus $7$ for our $[\![72,12,6]\!]$. (v) Word counts show that the only weight-$6$ stabilizers are the $72$ check rows ($36$ per Pauli type), and no stabilizers of weight $7$--$9$ exist. The row-pair minimization is therefore exhaustive over all stabilizer pairs, so the locality is exactly $9$, not merely an upper bound.

\ifCLASSOPTIONcaptionsoff
  \newpage
\fi

\bibliographystyle{IEEEtran}
\bibliography{references}

@inproceedings{GG23,
  author    = {L. Golowich and V. Guruswami},
  title     = {Quantum locally recoverable codes},
  booktitle = {Proc. 2025 ACM-SIAM Symposium on Discrete Algorithms (SODA)},
  pages     = {5512--5522},
  year      = {2025},
  doi       = {10.1137/1.9781611978322.188}
}

@article{LCEL25,
  author  = {G. Luo and B. Chen and M. F. Ezerman and S. Ling},
  title   = {Bounds and constructions of quantum locally recoverable codes from quantum {CSS} codes},
  journal = {IEEE Trans. Inf. Theory},
  volume  = {71},
  number  = {3},
  pages   = {1794--1802},
  year    = {2025},
  doi     = {10.1109/TIT.2025.3533494}
}

@misc{GHMR23,
  author = {C. Galindo and F. Hernando and C. Munuera and D. Ruano},
  title  = {Optimal pure quantum {$(r,\delta)$}-locally recoverable codes from matrix-product construction},
  note   = {arXiv:2310.15703}
}

@article{SRT24,
  author  = {S. Sharma and V. Ramkumar and I. Tamo},
  title   = {Quantum locally recoverable codes via good polynomials},
  journal = {IEEE J. Sel. Areas Inf. Theory},
  volume  = {6},
  pages   = {100--110},
  year    = {2025},
  doi     = {10.1109/JSAIT.2025.3567480}
}

@misc{SRBB26,
  author = {E. Stylianou and V. Ramkumar and H. Boche and R. Bitar},
  title  = {{CSS} quantum {LRCs} with intersecting recovery sets: Constructions and bounds},
  note   = {arXiv:2608.10912}
}

@misc{BGL25,
  author = {K. Bu and W. Gu and X. Li},
  title  = {Quantum locally recoverable code with intersecting recovery sets},
  note   = {arXiv:2501.10354}
}

@misc{SB26,
  author = {E. Stylianou and H. Boche},
  title  = {Bounds for pure disjoint {$(r,\delta)$}-quantum locally recoverable codes},
  note   = {arXiv:2608.10922}
}

@misc{GKT26,
  author = {V. Guruswami and R. Kshirsagar and P. Trivedi},
  title  = {Quantum hierarchical locally recoverable codes},
  note   = {arXiv:2606.06736}
}

@misc{KB26a,
  author = {V. Kumar and R. Bandi},
  title  = {Alphabet-dependent bounds for pure quantum {$(r,\rho)$}-locally recoverable codes},
  note   = {arXiv:2608.28650}
}

@article{LLLLL25,
  author  = {Y. Li and S. Li and H. Lao and G. Luo and S. Ling},
  title   = {On optimal quantum {LRCs} from the {Hermitian} construction and {$t$}-designs},
  journal = {IEEE Trans. Inf. Theory},
  volume  = {72},
  number  = {8},
  pages   = {5556--5571},
  year    = {2026},
  doi     = {10.1109/TIT.2026.3697209}
}

@misc{LLLL25b,
  author = {Y. Li and S. Li and G. Luo and S. Ling},
  title  = {Improved bounds and optimal constructions of pure quantum locally recoverable codes},
  note   = {arXiv:2512.07256}
}

@article{ZC25,
  author  = {K. Zhou and M. Cao},
  title   = {Optimal quantum {$(r,\delta)$}-locally repairable codes via classical ones},
  journal = {J. Combin. Theory Ser. A},
  volume  = {223},
  pages   = {Art. no. 106212},
  year    = {2026},
  doi     = {10.1016/j.jcta.2026.106212}
}

@article{CZ25,
  author  = {M. Cao and K. Zhou},
  title   = {Optimal quantum {$(r,\delta)$}-locally repairable codes from matrix-product codes},
  journal = {IEEE Trans. Inf. Theory},
  volume  = {72},
  number  = {8},
  pages   = {5572--5591},
  year    = {2026},
  doi     = {10.1109/TIT.2026.3691784}
}

@misc{YFL26,
  author = {R. Yang and Q. Fu and L. Lu},
  title  = {Quantum locally repairable codes from negacyclic and repeated-root cyclic codes over small fields},
  note   = {arXiv:2608.21852}
}

@misc{RRB26,
  author = {R. P. Rajpurohit and M. Bhaintwal},
  title  = {Constructions of quantum {$(r,\delta)$}-{LRCs} from cyclic codes},
  note   = {arXiv:2606.09522}
}

@misc{GHMM26a,
  author = {C. Galindo and F. Hernando and H. Mart{\'\i}n-Cruz and R. Matsumoto},
  title  = {Impure codes exceeding the pure bounds for quantum local recovery},
  note   = {arXiv:2604.03569}
}

@misc{Mat26,
  author = {R. Matsumoto},
  title  = {Information locality of a quantum locally recoverable code},
  note   = {arXiv:2608.04403}
}

@article{Mat25,
  author  = {R. Matsumoto},
  title   = {Reducing measurements in quantum erasure correction by quantum local recovery},
  journal = {Comput. Appl. Math.},
  volume  = {46},
  pages   = {Art. no. 15},
  year    = {2026},
  doi     = {10.1007/s40314-026-03881-4}
}

@misc{LLLLZ26,
  author = {Y. Li and S. Ling and Z. Lu and G. Luo and S. Zhu},
  title  = {Entanglement-assisted quantum locally recoverable codes: Characterizations, bounds, and constructions},
  note   = {arXiv:2607.27091}
}

@misc{KB26b,
  author = {V. Kumar and R. Bandi},
  title  = {Entanglement-assisted quantum locally recoverable codes: Bounds, optimal constructions, and achievability},
  note   = {arXiv:2608.06854}
}

@misc{KMS26,
  author = {R. Kshirsagar and G. L. Matthews and J. Shapiro},
  title  = {Entanglement-assisted quantum locally recoverable codes: bounds and constructions with availability},
  note   = {arXiv:2608.09886}
}

@misc{GHMM26b,
  author = {C. Galindo and F. Hernando and H. Mart{\'\i}n-Cruz and R. Matsumoto},
  title  = {Entanglement assisted quantum {$(r,\delta)$}-locally recoverable codes},
  note   = {arXiv:2608.17118}
}

@article{MMM04,
  author  = {D. J. C. MacKay and G. Mitchison and P. L. McFadden},
  title   = {Sparse-graph codes for quantum error correction},
  journal = {IEEE Trans. Inf. Theory},
  volume  = {50},
  number  = {10},
  pages   = {2315--2330},
  year    = {2004}
}

@article{BCGMRY23,
  author  = {S. Bravyi and A. W. Cross and J. M. Gambetta and D. Maslov and P. Rall and T. J. Yoder},
  title   = {High-threshold and low-overhead fault-tolerant quantum memory},
  journal = {Nature},
  volume  = {627},
  pages   = {778--782},
  year    = {2024},
  doi     = {10.1038/s41586-024-07107-7}
}

@misc{RM25,
  author = {S. Rabeti and H. Mahdavifar},
  title  = {List decoding and new bicycle code constructions for quantum {LDPC} codes},
  note   = {arXiv:2511.02951}
}

@misc{RM26,
  author = {S. Rabeti and H. Mahdavifar},
  title  = {Univariate bicycle quantum {LDPC} codes: Explicit logical structure and distance bounds},
  note   = {arXiv:2605.14173}
}

@misc{DBC26,
  author = {A. J. Davenport and J. Blue and I. Chuang},
  title  = {Generalized bicycle codes as cyclic submodules and their automorphism structure},
  note   = {arXiv:2606.05044}
}

@misc{LGLY26,
  author = {L. Lu and G. Guo and Y. Liu and R. Yang},
  title  = {Quantum bicycle {LDPC} codes with high {$kd^2/n$} from divisor-driven search},
  note   = {arXiv:2608.09115}
}

@misc{Gal26,
  author = {A. A. Galimova},
  title  = {Independent trivariate bicycle codes},
  note   = {arXiv:2603.17703}
}

@misc{ATB26,
  author = {A. Aydin and I. Tamo and A. Barg},
  title  = {Breaking the bicycle frame: Coset-based quantum {LDPC} codes},
  note   = {arXiv:2606.17268}
}

@misc{SCM26,
  author = {E. Sabo and M. B. Can and D. Marquis},
  title  = {Spectral theory of semisimple bivariate bicycle codes},
  note   = {arXiv:2608.27565}
}

@misc{LYG26,
  author = {L. Lu and R. Yang and G. Guo},
  title  = {Quantum bivariate bicycle codes with weight-8 checks surpassing the {BB} benchmark},
  note   = {arXiv:2609.06572}
}

@misc{OK25,
  author = {K. Okada and K. Kasai},
  title  = {Random construction of quantum {LDPC} codes},
  note   = {arXiv:2511.04634}
}

@misc{BCNB26,
  author = {A. S. Bhave and N. Choudhury and A. Nemec and K. Basu},
  title  = {{BiBiEQ}: Bivariate bicycle codes on erasure qubits},
  note   = {arXiv:2602.07578}
}

\end{document}